\documentclass[
aps,
prl,
10pt,
twocolumn,
oneside,
preprintnumbers,
amsmath,
amssymb,
flushbottom,
nofootinbib,
superscriptaddress,
floatfix]{revtex4-2}

\usepackage[T1]{fontenc}
\usepackage[utf8]{inputenc}
\usepackage{microtype}
\usepackage{physics}
\usepackage{xspace}
\usepackage{braket}
\usepackage{graphicx}
\usepackage{bm}
\usepackage{booktabs}
\usepackage[svgnames,dvipsnames,table,x11names]{xcolor}
\usepackage{mathrsfs}
\usepackage{amsmath,amssymb,amsthm}
\usepackage{mathtools}
\usepackage{hyperref}

\newcommand{\Op}{\mathcal{O}}
\newcommand{\M}{\mathcal{M}}
\newcommand{\wb}{\bar{w}}
\newcommand{\Eq}[1]{Eq.~\eqref{#1}}

\newcommand{\ipf}[2]{\langle #1|#2\rangle}
\newcommand{\Gram}{\mathcal{G}}

\allowdisplaybreaks

\hypersetup{
    pdfencoding=unicode,
	colorlinks=true,
	urlcolor=black,
    linkcolor=black,
    citecolor=black,
    pdftitle={Duality of Operator Mixing Across Loop Orders from Unitarity}
}

\makeatletter\g@addto@macro\bfseries{\boldmath}\makeatother

\begin{document}

\preprint{CERN-TH-2026-322}
\preprint{IRMP-CP3-26-41}

\title{Duality of Operator Mixing Across Loop Orders from Unitarity}

\author{Luigi~C.~Bresciani\,}
\email{luigi.bresciani@uclouvain.be}
\affiliation{Centre for Cosmology, Particle Physics and Phenomenology, Université catholique de Louvain, 1348 Louvain-la-Neuve, Belgium}
\affiliation{Dipartimento di Fisica e Astronomia ``G.~Galilei'', Università degli Studi di Padova,
35131 Padova, Italy}
\affiliation{Istituto Nazionale di Fisica Nucleare, Sezione di Padova, 35131 Padova, Italy}

\author{Nud\v zeim~Selimovi\'c\,}
\email{nudzeim.selimovic@cern.ch}
\affiliation{Theoretical Physics Department, CERN, 1211 Geneva, Switzerland}

\begin{abstract}
Anomalous-dimension matrices of effective field theories exhibit a hidden structure that ties their entries together in pairs, within and across loop orders. We show that, in any massless, weakly coupled theory, unitarity, CPT invariance, and analyticity make $\tan(\frac{\pi}{2}D)$, with $D$ the dilatation operator, Hermitian on the dispersive parts of form factors. At leading order, this implies a duality between operator mixings in opposite directions, where the 1-loop mixing of an operator into a longer one fixes the leading multi-loop mixing of the longer operator back into it, up to a ratio of phase-space integrals of tree-level objects. The same duality shows that zeros and selection rules come in pairs across loop orders. As an illustration, we use this duality in the Standard Model Effective Field Theory to reproduce known 1- and 2-loop results and to derive new 3-loop anomalous dimensions, without evaluating a single loop integral.
\end{abstract}

\maketitle

\pdfbookmark[1]{Introduction}{Introduction}
\paragraph{\textbf{Introduction.}}

In effective field theories (EFTs), anomalous dimensions bridge the ultraviolet (UV), where operators are generated, and the infrared (IR), where their effects are measured.
In the phenomenologically relevant Standard Model EFT (SMEFT) \cite{Buchmuller:1985jz,Grzadkowski:2010es,Brivio:2017vri,Isidori:2023pyp,Aebischer:2025qhh}, the complete 1-loop anomalous-dimension matrix at dimension 6 \cite{Jenkins:2013zja,Jenkins:2013wua,Alonso:2013hga} has become a standard analysis ingredient, as it propagates the Wilson coefficients from the matching scale down to the electroweak scale and correlates observables that would otherwise appear unrelated.
The growing precision of the experimental program, together with the consistent inclusion of 1-loop matching, calls for 2-loop results that have recently become available \cite{Born:2026xkr,Ibarra:2024tpt,Zhang:2025ywe,DiNoi:2025tka,Aebischer:2022anv,Born:2024mgz,DiNoi:2024ajj,Duhr:2025zqw,DiNoi:2025arz,Haisch:2025lvd,Haisch:2025vqj,Duhr:2025yor,Banik:2025wpi,Naterop:2024cfx,Naterop:2025lzc,Naterop:2025cwg,Aebischer:2025hsx,Jenkins:2023bls,EliasMiro:2021jgu,Guedes:2025sax,Aebischer:2026zxv,Henriksson:2025hwi,Henriksson:2025vyi} and have already proven relevant in constraining physics beyond the Standard Model \cite{Allwicher:2023aql,Stefanek:2024kds,Haisch:2024wnw,Olgoso:2025jot,DiNoi:2025uhu,Mantani:2026fao,Born:2026tgm,Haisch:2026hij,Panico:2018hal}. 
In parallel, anomalous dimensions have been computed for general EFTs \cite{Fonseca:2025zjb,Fonseca:2025cls,Misiak:2025xzq,Aebischer:2025zxg,Aebischer:2025ddl}, allowing for the inclusion of new light states or additional symmetries in the low-energy theory.

In all these cases, the anomalous-dimension matrices turned out to be remarkably sparse, with far more vanishing entries than dimensional analysis and gauge invariance would suggest. 
Many of these zeros have since been understood in terms of selection rules based on helicity \cite{Cheung:2015aba}, angular momentum \cite{Jiang:2020rwz}, color \cite{Bern:2020ikv}, and operator length \cite{Bern:2019wie,Cao:2023adc}, the last stating that, at $L$ loops, an operator cannot mix into operators that are shorter by more than $L-1$ fields.
More recently, the helicity rules were extended to 2 loops \cite{Bresciani:2026yuw} and to all loop orders for the first length-allowed mixing of an operator into shorter ones \cite{Bresciani:2026yuw,Craig:2026oga}.
This progress has largely been driven by on-shell methods \cite{Mastrolia:2009dr,Caron-Huot:2016cwu,EliasMiro:2020tdv,Baratella:2020lzz,Jiang:2020mhe,Bern:2020ikv,Baratella:2020dvw,AccettulliHuber:2021uoa,EliasMiro:2021jgu,Baratella:2022nog,Machado:2022ozb,Bresciani:2023jsu,Bresciani:2024shu,Aebischer:2025zxg,Aebischer:2025ddl,Wu:2025qto,Baratella:2021guc,Shu:2021qlr}, in which anomalous dimensions are extracted from unitarity cuts of form factors rather than from off-shell Green's functions. 

However, the known selection rules do not exhaust all zeros. For instance, consider $\mathcal O_W=\epsilon^{IJK}W^{I\nu}_{\mu}W^{J\rho}_{\nu}W^{K\mu}_{\rho}$ and $\mathcal O_{eW}=(\bar l\sigma^{\mu\nu}e)\tau^IHW^I_{\mu\nu}$, both operators in the Warsaw basis \cite{Grzadkowski:2010es}.
The 1-loop mixing of $\mathcal O_W$ into $\mathcal O_{eW}$ vanishes \cite{Alonso:2013hga}, while, by the length selection rule \cite{Bern:2019wie}, $\mathcal O_{eW}$ can first mix into $\mathcal O_W$ at 2 loops.
None of the selection rules above forbid either entry, and indeed, the analogous entries in the strong sector are both non-vanishing \cite{Alonso:2013hga,EliasMiro:2020tdv,Born:2026xkr}.
At 1 loop, diagrams that mix $\mathcal O_W$ into $\mathcal O_{eW}$ exist, with the two $W$ bosons from the $\mathcal O_W$ vertex attaching to the lepton doublet and the Higgs, and none of them vanishes individually. 
Gauge invariance, however, allows one to reorganize their sum into a single structure where the two $W$ bosons attach to the two fermions of the dipole.
This requires one of them to couple to the right-handed electron, which the chiral structure of the Standard Model forbids.
In the opposite direction, at 2 loops, no such rearrangement is evident, and yet an explicit computation gives zero \cite{Born:2026xkr}.

So, is this a coincidence?
In this Letter, we show that it is not. 
The two zeros are an instance of a general structure of anomalous-dimension matrices that relates mixings in opposite directions across loop orders.
As we will show, the 1-loop mixing of an operator into a longer one and the leading multi-loop mixing in the opposite direction are complex conjugates of each other, up to a ratio of phase-space integrals of tree-level objects.
The pattern is striking in its predictive power, as it determines the leading multi-loop mixing of any operator into operators with fewer fields from 1-loop and tree-level data alone, with no multi-loop computation required.

\begin{figure}[t]
    \centering
    \includegraphics[width=0.95\linewidth]{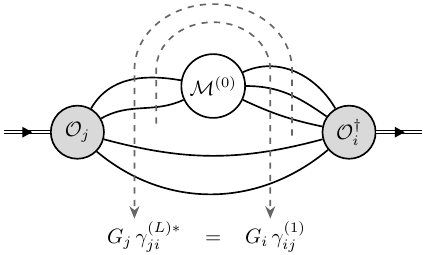}
    \caption{Phase-space overlap of the minimal form factors of $\Op_j$ and $\Op_i$ through the tree-level amplitude $\M^{(0)}$, for $\ell_j=4$, $\ell_i=5$, and $L=2$. The double lines represent the off-shell momentum $q$. The inner dashed curve marks the 2-particle cut of the 1-loop form factor of $\Op_j$ on the $\ell_i$-particle states, which gives $G_i\gamma^{(1)}_{ij}$, and the outer one marks the $(L+1)$-particle cut of the $L$-loop form factor of $\Op_i$ on the $\ell_j$-particle states, which gives $G_j\gamma^{(L)*}_{ji}$.}
    \label{fig:sandwich}
\end{figure}

The mechanism behind these relations is unitarity.
Both mixings are cuts of a single object, shown in Fig.~\ref{fig:sandwich}, the phase-space overlap of the form factors of the two operators through the tree-level amplitude.
Integrating first over either intermediate state gives one mixing or the other, because the tree-level amplitude is Hermitian when no internal propagator can go on shell.
The same mechanism relates the rates of a process and its inverse. Summed over final states, they are equal by unitarity and CPT.
At leading order in the couplings, they are equal channel by channel, and beyond leading order they can differ only through rescattering phases, as is familiar from baryogenesis \cite{Nanopoulos:1979gx,Kolb:1979qa}.
Here, the role of the rates is played by the overlaps of form factors through the tree-level amplitude, and that of the rescattering phases by the dilatation operator.

Other relations among renormalization-group coefficients across loop orders already exist.
In renormalizable theories, Weyl consistency conditions impose such relations on the $\beta$-functions of marginal couplings \cite{Jack:1990eb,Osborn:1991gm}.
In the Standard Model, they relate coefficients in the 3-loop gauge, 2-loop Yukawa, and 1-loop scalar-quartic $\beta$-functions \cite{Antipin:2013pya,Jack:2014pua}, while their extension to general gauge theories connects certain 4-loop gauge contributions to 3-loop Yukawa results \cite{Poole:2019kcm}.
In addition, unitarity has also been conjectured to imply the renormalization-group equations \cite{Chavda:2025aqm,Chavda:2025awr}.

Here, we go beyond renormalizable theories and uncover a new structure in the anomalous-dimension matrices of massless, weakly coupled EFTs, at linear order in their Wilson coefficients. 
Building on studies of the dilatation operator $D$ in $\mathcal N=4$ super Yang--Mills \cite{Beisert:2003ys,Zwiebel:2011bx,Wilhelm:2014qua,Nandan:2014oga,Koster:2014fva,Brandhuber:2014pta,Brandhuber:2015boa,Loebbert:2015ova,Brandhuber:2016fni}---recently generalized to arbitrary weakly coupled theories \cite{Caron-Huot:2016cwu,EliasMiro:2020tdv,DeAngelis:2023bmd}---and using unitarity, CPT invariance, and analyticity, we show that $\tan(\frac{\pi}{2}D)$ is Hermitian on the dispersive parts of form factors with respect to the phase-space inner product, to all orders in the couplings.
Expanded at leading order, this yields the relations between mixings in opposite directions described above.
We illustrate this structure in the dimension-6 SMEFT, reproducing known 1- and 2-loop results and deriving the 3-loop mixing of $(H^\dagger H)^3$ into the Higgs--gauge operators, without computing any loop integrals.

\smallskip
\pdfbookmark[1]{Form factors and Hermiticity}{Form factors and Hermiticity}
\paragraph{\textbf{Form factors and Hermiticity.}}

We consider a weakly coupled, unitary quantum field theory of massless particles in four dimensions with marginal couplings collectively denoted by $g$ and counted as $g\sim g_{\rm gauge}\sim y\sim\sqrt\lambda$, for gauge, Yukawa, and quartic couplings, respectively.
The theory is deformed by a basis of operators of a common mass dimension $d>4$, $\mathcal L^{(d)}=\sum_ic_i\,\Op_i$, normalized without explicit couplings.
Renormalization mixes the operators and the associated coefficients:
\begin{equation}
    \dot c_i \equiv \mu\frac{\dd c_i}{\dd\mu}=\sum_j\gamma_{ij}\,c_j\,,
    \qquad
    \gamma_{ij}=\sum_{L\ge1}\gamma^{(L)}_{ij}\,,
    \label{eq:rge}
\end{equation}
where $\gamma$ is the UV anomalous-dimension matrix and $\gamma^{(L)}_{ij}$ represents the $L$-loop mixing of $\Op_j$ into $\Op_i$.

The form factor associated with a local operator $\Op_i$ is defined as
\begin{equation}
    F_i(X;q) = \langle X | \mathcal O_i(q) | 0 \rangle\,,
\end{equation}
where $\langle X|$ is an outgoing multi-particle on-shell state and $q$, with $q^2=s>0$, denotes the off-shell momentum injected by the operator.
We write $F_i=\sum_{L\ge0}F^{(L)}_i$ for its loop expansion.
The minimal configurations $X_i$ are those with the fewest particles on which the tree-level form factor $F^{(0)}_i$ does not vanish.
Their number of particles is the length $\ell_i$ of the operator, and the minimal form factor $F^{(0)}_i(X_i)$ is a polynomial in spinor brackets that does not depend on the couplings \cite{Shadmi:2018xan,Ma:2019gtx,Durieux:2019eor,Durieux:2019siw}.
Operators whose minimal form factors are supported on the same configurations form a class, and, for simplicity, we take each class to consist of a single operator, as in all the examples below.

We define the inner product of form factors as
\begin{equation}
     \langle F_i | F_j \rangle = \sum_X \int \dd \Phi_X \, F_i(X;q)^*\, F_j(X;q)\,,
\end{equation}
where $X$ runs over the species, helicities, and internal labels of the particles, and $\dd\Phi_X$ is their Lorentz-invariant phase-space measure.
We write $\ipf{F_i}{F_j}_{X}$ for the restriction of the phase-space integral to the configuration $X$.
On minimal form factors, the inner product defines the norm of each operator, $G_i=\ipf{F^{(0)}_i}{F^{(0)}_i}_{X_i}$, which is positive, proportional to $s^{d-2}$, and given by phase-space integrals of polynomials in spinor brackets (see the Appendix).
Minimal form factors of different classes live on different configurations and are thus orthogonal.

Unitarity and the CPT theorem imply \cite{Watson:1952ji,Watson:1954uc,Karowski:1978vz,Caron-Huot:2016cwu,EliasMiro:2020tdv}
\begin{equation}
    F_i = S F^*_i\,,
    \label{eq:uni+cpt}
\end{equation}
where $S=1+i\mathcal M$ is the scattering matrix and $F^*_i$ is the form factor with incoming states,
while the analyticity of form factors entails \cite{Caron-Huot:2016cwu}
\begin{equation}
    F_i = e^{-i\pi D}F_i^*\,,
    \label{eq:analyticity}
\end{equation}
where $D=\sum_{a\in X} p_a^\mu\,\partial/\partial p_a^\mu$ is the dilatation operator with the classical dimension subtracted, acting as $-\mu\,\partial/\partial\mu$ on massless form factors in dimensional regularization.
Both Eqs.~\eqref{eq:uni+cpt} and \eqref{eq:analyticity} become linear relations between the dispersive ($\Re F_i$) and absorptive ($\Im F_i$) parts of the UV-renormalized, IR-regulated form factors.
In particular, writing $e^{-i\pi D}=(1-it)(1+it)^{-1}$ with $t=\tan(\frac{\pi}{2}D)$, Eq.~\eqref{eq:analyticity} reads $(1+it)F_i=(1-it)F_i^*$, or
\begin{equation}
    \Im F_i=-\tan(\tfrac{\pi}{2}D)\Re F_i\,.
    \label{eq:ImRe-D}
\end{equation}
Similarly, writing $S=(1+\frac{i}{2}K)(1-\frac{i}{2} K)^{-1}$, where unitarity makes the $K$-matrix Hermitian \cite{Chung:1995dx}, Eq.~\eqref{eq:uni+cpt} reads $(1-\frac i2K)F_i=(1+\frac i2K)F_i^*$, i.e.,
\begin{equation}
    \Im F_i=\tfrac{1}{2}K\Re F_i\,.
    \label{eq:ImRe-K}
\end{equation}
Thus, the relation $e^{-i\pi D}F_i^*=SF_i^*$ states that $\tan(\frac{\pi}{2}D)=-\frac12K$ on dispersive form factors, and the Hermiticity of $K$ with respect to the phase-space inner product gives
\begin{equation}
    \ipf{\Re F_i}{\tan(\tfrac{\pi }{2}D)\Re F_j} = \ipf{\tan(\tfrac{\pi }{2}D) \Re F_i}{\Re F_j}\,,
    \label{eq:selfadj}
\end{equation}
to all orders in the couplings.
All functions of $D$ are defined by their power series, which terminate at each order in the couplings and in the dimensional regulator, since form factors are then polynomials in $\log(s/\mu^2)$, on which $D$ acts as $2\,\partial/\partial\log(s/\mu^2)$ at fixed ratios of the invariants.
At leading order, the $K$-matrix $K=\M(1+\frac i2\M)^{-1}$ reduces to the tree-level amplitude $\M^{(0)}$ with principal-value propagators.

In a theory in which the couplings do not run and IR divergences are absent, $D\Re F_j=\sum_k\Re F_k\,\gamma_{kj}$, and \Eq{eq:selfadj} reduces to the self-adjointness of $\gamma$ with respect to the two-point function, a familiar property of the dilatation operator of conformal theories (see, e.g., Refs.~\cite{Kehrein:1992fn,Braun:2003rp,Beisert:2003tq,Beisert:2004ry}).
In planar $\mathcal N=4$ super Yang--Mills theory, this property relates the leading length-changing interactions in opposite directions \cite{Beisert:2003ys,Zwiebel:2011bx}.

\smallskip
\pdfbookmark[1]{Duality at leading order}{Duality at leading order}
\paragraph{\textbf{Duality at leading order.}}

In theories where $D$ also acts on the running couplings and on IR logarithms, the content of \Eq{eq:selfadj} has to be extracted order by order in the couplings.
The form factor $F^{(L)}_k(X)$ is of order $g^{n_X-\ell_k+2L}$, with $n_X$ the number of particles of $X$, and $\gamma^{(L)}_{kj}$ is of order $g^{\ell_k-\ell_j+2L}$ \cite{Jenkins:2013sda} (see the Appendix).
By the length selection rule \cite{Bern:2019wie}, $F^{(L)}_k(X)$ vanishes for $n_X<\ell_k-L+1$ and $\gamma^{(L)}_{kj}$ vanishes for $\ell_k<\ell_j-L+1$.
Hence, every entry $\gamma_{kj}$ is at least of order $g^{|\ell_k-\ell_j|+2}$, and only the 1-loop contributions for $\ell_k\ge\ell_j$ and the $(\ell_j-\ell_k+1)$-loop contributions for $\ell_k<\ell_j$ can reach this order.
These leading entries are fixed by tree-level objects through 2- and $(\ell_j-\ell_k+2)$-particle cuts, respectively, and are thus scheme independent under
finite renormalizations that respect the length selection rule \cite{Bresciani:2026yuw}.

The expansion of the tangent in \Eq{eq:selfadj} gives
\begin{equation}
    \ipf{\Re F_i}{D\Re F_j}
    =
    \ipf{D\Re F_i}{\Re F_j}
    +O(D^3)\,.
\end{equation}
We define $H_{ij}\equiv\ipf{\Re F_i}{D\Re F_j}$.
The cubic and higher terms in $D$ are suppressed by at least two powers of the couplings (see the Appendix), so that the leading-order relation is $H_{ij}=H_{ji}^*$.
For definiteness, we take $\ell_i\ge\ell_j$ and define $L=\ell_i-\ell_j+1$, so that $H_{ij}$ and $H_{ji}$, as well as the leading entries $\gamma^{(1)}_{ij}$ and $\gamma^{(L)}_{ji}$, are of order $g^{L+1}$. 

To evaluate these matrix elements, we use the Callan--Symanzik equation \cite{Callan:1970yg,Symanzik:1970rt}\footnote{The equation for $\Re F_j$ follows by taking the dispersive part of the Callan--Symanzik equation for the full form factor.
At timelike kinematics, the IR logarithms also have imaginary parts, so that the full IR operator is $\Gamma+i\Gamma_{\rm abs}$, and its contribution to the dispersive equation is
$-\Gamma\Re F_j+\Gamma_{\rm abs}\Im F_j$. The dots in \Eq{eq:rg} hence include this second term.
Since both $\Gamma_{\rm abs}$ and $\Im F_j$ require at least 1 loop, their product is suppressed by four powers of the couplings with respect to a tree-level form factor and does not contribute at leading order.}
\begin{equation}
    D\Re F_j
    =
    \sum_k\Re F_k\,\gamma_{kj}
    +\beta_g\partial_g\Re F_j
    -\Gamma\Re F_j+\dots\,,
    \label{eq:rg}
\end{equation}
where $\beta_g\partial_g$ denotes the sum over the running marginal couplings and $\Gamma$ is the IR anomalous-dimension operator 
at Euclidean kinematics 
\cite{Sterman:2002qn,Becher:2009cu,Catani:1998bh}. 
We define the tree-level overlaps, i.e., the leading Gram-matrix elements, as
\begin{equation}
    \Gram_{ik}^{(0)}
    =
    \ipf{F_i^{(0)}}{F_k^{(0)}}_{X_i}\,,
    \quad
    \Gram_{ki}^{(0)}
    =
    \Gram_{ik}^{(0)*}\,,
    \quad
    \ell_i\ge\ell_k\,,
    \label{eq:G}
\end{equation}
so that $\Gram_{ii}^{(0)}=G_i$.
For $\ell_k<\ell_i$, the form factor of $\Op_k$ on the minimal configurations $X_i$ is non-minimal, and $\Gram_{ik}^{(0)}$ is of order $g^{\ell_i-\ell_k}$ in the couplings.
For $\ell_k=\ell_i$, instead, $\Gram_{ik}^{(0)}=G_i \delta_{ik}$, since distinct operators of the same length belong to different classes.

Coupling counting restricts the leading contribution to $H_{ij}$ to the configurations $X_i$, where $\Re F_i$ reduces to its minimal tree-level form factor (see the Appendix). Inserting \Eq{eq:rg} then selects tree-level form factors multiplied by 1-loop anomalous dimensions, 1-loop $\beta$-functions, and the 1-loop IR operator, giving
\begin{equation}
    H_{ij}
    =
    \sum_k\Gram_{ik}^{(0)}\gamma^{(1)}_{kj}
    +\beta_g^{(1)}\partial_g\Gram_{ij}^{(0)}
    -\ipf{F_i^{(0)}}{\Gamma^{(1)}F_j^{(0)}}_{X_i}\,.
\end{equation}
The coupling derivative acts on the overlap because the minimal form factor $F_i^{(0)}(X_i)$ is coupling independent. The sum runs over $\ell_j\le\ell_k\le\ell_i$, with its upper limit following from the tree-level support on $X_i$, and its lower limit from the absence of 1-loop mixing into shorter operators \cite{Bern:2019wie}.

The matrix element in the opposite direction, $H_{ji}$, receives leading contributions from every intermediate multiplicity
$\ell_j\le n_X\le\ell_i$.
On the minimal configurations $X_k$ of an operator of length $\ell_k$, the tree-level form factor $F_j^{(0)}(X_k)$ multiplies the leading mixing of $\Op_i$ into $\Op_k$, which first appears at $\ell_i-\ell_k+1$ loops \cite{Bern:2019wie}. For $\ell_k<\ell_i$, the $\beta$-function and IR terms acting on $\Re F_i(X_k)$ are subleading, since this form factor already starts at loop level. 
For $\ell_k=\ell_i$, the minimal tree-level form factor supplies an additional IR term, while its coupling derivative vanishes. Consequently,
\begin{equation}
    H_{ji}
    =
    \sum_k\Gram_{jk}^{(0)}
    \gamma^{(\ell_i-\ell_k+1)}_{ki}
    -\ipf{F_j^{(0)}}{\Gamma^{(1)}F_i^{(0)}}_{X_i}\,,
\end{equation}
with the same range of intermediate lengths.

At 1 loop, $\Gamma^{(1)}$ acts on each configuration as a Hermitian matrix on the internal labels of its particles (see the Appendix), so that it is Hermitian with respect to the phase-space inner product. Hence,
$\ipf{F_j^{(0)}}{\Gamma^{(1)}F_i^{(0)}}_{X_i}^*=\ipf{F_i^{(0)}}{\Gamma^{(1)}F_j^{(0)}}_{X_i}$.
The IR contributions therefore cancel in $H_{ij}=H_{ji}^*$, and, using $\Gram_{jk}^{(0)*}=\Gram_{kj}^{(0)}$, we obtain
\begin{equation}
    \sum_k\Gram_{ik}^{(0)}\gamma^{(1)}_{kj}
    +\beta^{(1)}_g\partial_g\Gram_{ij}^{(0)}
    =
    \sum_k\gamma^{(\ell_i-\ell_k+1)*}_{ki}
    \Gram_{kj}^{(0)}\,,
    \label{eq:main}
\end{equation}
where both sums run over $\ell_j\le\ell_k\le\ell_i$.
This equation, together with Eq.~\eqref{eq:selfadj}, represents the main result of this Letter.

For $\ell_i=\ell_j$, all intermediate operators have the same length, so that only the terms $k=i$ on the left and $k=j$ on the right survive, and the $\beta$-function term vanishes because minimal form factors are coupling independent.
Thus,
\begin{equation}
    G_i\,\gamma^{(1)}_{ij}
    =
    G_j\,\gamma^{(1)*}_{ji}\,,
    \qquad
    \ell_i=\ell_j\,,
    \label{eq:equal}
\end{equation}
for any two operators of the same length, including $i=j$, so that the 1-loop anomalous-dimension matrix in each sector of fixed length is self-adjoint with respect to the inner product of the minimal form factors.

For $\ell_i>\ell_j$, the terms $k=i$ on the left and $k=j$ on the right of \Eq{eq:main} contain the two mixings in opposite directions. 
Every additional term, including the $\beta$-function term, contains
an overlap between a minimal and a non-minimal tree-level form factor, $\Gram^{(0)}_{ik}$ with $\ell_k<\ell_i$ or $\Gram^{(0)}_{kj}$ with $\ell_k>\ell_j$, multiplied by a 1-loop quantity or by a leading entry with fewer than $L$ loops.
These overlaps often vanish identically by field content, helicity, or Bose/Fermi symmetry, and \Eq{eq:main} then reduces to the duality relation
\begin{equation}
    G_i\,\gamma^{(1)}_{ij}
    =
    G_j\,\gamma^{(L)*}_{ji}\,,
    \qquad
    L=\ell_i-\ell_j+1\,,
    \label{eq:duality}
\end{equation}
as represented in Fig.~\ref{fig:sandwich}.\footnote{With multiple operators in a class, the norm $G_i$ becomes the Gram matrix of their minimal form factors, and the relations in Eqs.~\eqref{eq:equal} and \eqref{eq:duality} acquire sums over the operators of each class. For instance, Eq.~\eqref{eq:duality} becomes
\begin{equation}
    \sum_{k\in[i]}G_{ik}\,\gamma^{(1)}_{kj}=\sum_{k\in[j]}\gamma^{(L)*}_{ki}\,G_{kj}\,,
    \qquad
    L=\ell_i-\ell_j+1\,,
\end{equation}
where $[i]$ is the class of $\Op_i$ and $G_{ik}=\ipf{F^{(0)}_i}{F^{(0)}_k}_{X_i}$.}
The 1-loop mixing of the shorter operator into the longer one and the $L$-loop mixing in the opposite direction are complex conjugates of each other, up to the ratio of the norms $G_j/G_i$.

\smallskip
\pdfbookmark[1]{Consequences}{Consequences}
\paragraph{\textbf{Consequences.}}

The derived relations have three immediate consequences for the structure of anomalous-dimension matrices.

First, zeros come in pairs across loop orders, and the selection rules map onto each other. 
For pairs that obey \Eq{eq:duality}, the positivity of the norms gives $\gamma^{(L)}_{ji}=(G_i/G_j)\,\gamma^{(1)*}_{ij}$, and hence $\gamma^{(1)}_{ij}$ vanishes if and only if $\gamma^{(L)}_{ji}$ does, regardless of the origin of the zero.
The 1-loop helicity selection rule requires $w_i\ge w_j$ and $\wb_i\ge\wb_j$ for $\gamma^{(1)}_{ij}\neq0$ \cite{Cheung:2015aba}, where $(w_i,\wb_i)=(\ell_i-h_i,\ell_i+h_i)$ are the holomorphic and anti-holomorphic weights of $\Op_i$, with $h_i$ the total helicity of its minimal configuration.
Since $\ell_i-\ell_j=L-1$, these conditions are equivalent to $\wb_j\ge\wb_i-2(L-1)$ and $w_j\ge w_i-2(L-1)$, which are the necessary conditions for $\gamma^{(L)}_{ji}\neq0$ derived in Ref.~\cite{Bresciani:2026yuw}, and non-holomorphic Yukawa couplings relax both sets of conditions by two units in the same way.
The higher-loop helicity selection rules of Ref.~\cite{Bresciani:2026yuw} therefore follow from the 1-loop ones, and conversely, for every pair, even when the additional terms of \Eq{eq:main} are present, since they vanish whenever the conditions above fail. 
In fact, the tree-level overlaps obey the same weight bounds \cite{Cheung:2015aba} and, by induction in $L$, so do the leading entries that multiply them.

Second, \Eq{eq:equal} implies that, in each sector of fixed length, $G^{1/2}\gamma^{(1)}G^{-1/2}$ is Hermitian, so that $\gamma^{(1)}$ is diagonalizable there with real eigenvalues.
Since 1-loop mixing never shortens operators \cite{Bern:2019wie}, the whole 1-loop anomalous-dimension matrix at fixed dimension has a real spectrum, even for complex couplings.

Third, leading multi-loop mixings follow from 1-loop data.

When the additional terms of \Eq{eq:main} vanish, $\gamma^{(L)}_{ji}$ is fixed by $\gamma^{(1)}_{ij}$ and the ratio of two norms.
Otherwise, since $G_j>0$, \Eq{eq:main} determines it recursively in $L$ from 1-loop anomalous dimensions, 1-loop $\beta$-functions, and tree-level overlaps.

\smallskip
\pdfbookmark[1]{Applications}{Applications}
\paragraph{\textbf{Applications.}}

We illustrate the duality with the dimension-6 SMEFT operators in a slightly modified Warsaw basis \cite{Grzadkowski:2010es} and relate 1-loop mixings to 1-, 2-, and 3-loop ones.
The operators, their norms, and our conventions are given in Table~\ref{tab:ops}.

\begin{table}[t]
\renewcommand{\arraystretch}{1.5}
\begin{ruledtabular}
\begin{tabular}{cccc}
Operator & Definition & $\ell$ & $N$\\
\hline
${}^\ddagger\mathcal O^+_G$ & $f^{ABC}G^{+A\nu}_{\mu}G^{B\rho}_{\nu}G^{C\mu}_{\rho}$ & 3 & $3/10$\\
${}^\ddagger\mathcal O^+_W$ & $\epsilon^{IJK}W^{+I\nu}_{\mu}W^{J\rho}_{\nu}W^{K\mu}_{\rho}$ & 3 & $3/40$\\
${}^\ddagger\mathcal O^+_{HG}$ & $H^\dagger H\,G^{+A}_{\mu\nu}G^{A\mu\nu}$ & 4 & $1/15$\\
${}^\ddagger\mathcal O^+_{HW}$ & $H^\dagger H\,W^{+I}_{\mu\nu}W^{I\mu\nu}$ & 4 & $1/40$\\
${}^\ddagger\mathcal O^+_{HB}$ & $H^\dagger H\,B^+_{\mu\nu}B^{\mu\nu}$ & 4 & $1/120$\\
${}^\ddagger\mathcal O^+_{HWB}$ & $H^\dagger\tau^IH\,W^{+I}_{\mu\nu}B^{\mu\nu}$ & 4 & $1/80$\\
${}^\ddagger\mathcal O^{pr}_{uG}$ & $(\bar q_p\sigma^{\mu\nu}T^Au_r)\tilde H\,G^A_{\mu\nu}$ & 4 & $1/15$\\
${}^\ddagger\mathcal O^{pr}_{dG}$ & $(\bar q_p\sigma^{\mu\nu}T^Ad_r)H\,G^A_{\mu\nu}$ & 4 & $1/15$\\
${}^\ddagger\mathcal O^{pr}_{eW}$ & $(\bar l_p\sigma^{\mu\nu}e_r)\tau^IH\,W^I_{\mu\nu}$ & 4 & $1/20$\\
${}^\ddagger\mathcal O^{pr}_{uW}$ & $(\bar q_p\sigma^{\mu\nu}u_r)\tau^I\tilde H\,W^I_{\mu\nu}$ & 4 & $3/20$\\
${}^\ddagger\mathcal O^{pr}_{dW}$ & $(\bar q_p\sigma^{\mu\nu}d_r)\tau^IH\,W^I_{\mu\nu}$ & 4 & $3/20$\\
$\mathcal O_H$ & $(H^\dagger H)^3$ & 6 & $1/40$\\
\end{tabular}
\end{ruledtabular}
\caption{Operators used in the examples, their length $\ell$, and their rescaled norm $N=(4\pi)^{2\ell-3}G/s^4$, summed over colors and isospin with the symmetry factors of identical particles, for each flavor component (see the Appendix).
Operators marked with $\ddagger$ are non-Hermitian.
Here $X^+_{\mu\nu}=\frac12(X_{\mu\nu}-i\tilde X_{\mu\nu})$, with $\tilde X_{\mu\nu}=\frac12\epsilon_{\mu\nu\rho\sigma}X^{\rho\sigma}$ ($\epsilon_{0123}=1$), so that $\mathcal O^+_{(H)X}=\frac12(\mathcal O_{(H)X}-i\mathcal O_{(H)\tilde X})$ in terms of the Warsaw-basis operators. Correspondingly, $C_{(H)X}\mathcal O_{(H)X}+C_{(H)\tilde X}\mathcal O_{(H)\tilde X}=C^+_{(H)X}\mathcal O^+_{(H)X}+\text{h.c.}$, with $C^+_{(H)X}=C_{(H)X}+iC_{(H)\tilde X}$.
We follow the conventions of Refs.~\cite{Jenkins:2013zja,Jenkins:2013wua,Alonso:2013hga}, with $V\supset\lambda(H^\dagger H)^2$, except for the Yukawa matrices, which we define by $\mathcal L\supset-(\bar q_pY_u^{pr}u_r\tilde H+\bar q_pY_d^{pr}d_rH+\bar l_pY_e^{pr}e_rH+\text{h.c.})$.}
\label{tab:ops}
\end{table}

\emph{1-loop/1-loop duality.}
The operator $\mathcal O^+_{HG}$ and the chromomagnetic dipoles renormalize each other at 1 loop~\cite{Jenkins:2013wua,Alonso:2013hga}:\footnote{We keep flavor indices implicit in the equations below. A Yukawa matrix $Y$ multiplies a coefficient as a matrix in flavor space, and $Y^\dagger$ acts on a flavor matrix $C$ as $\Tr[Y^\dagger C]$.}
\begin{gather}
\label{eq:HGuG}
    16\pi^2
    \begin{pmatrix}\dot C_{uG}\\ \dot C_{dG}\end{pmatrix}
    \supset-4\,g_3
    \begin{pmatrix}Y_u\\ Y_d\end{pmatrix}
    C^+_{HG}\,,
    \\
    16\pi^2\,\dot C^+_{HG}\supset-4\,g_3
    \begin{pmatrix}Y_u^\dagger & Y_d^\dagger\end{pmatrix}
    \begin{pmatrix}C_{uG}\\ C_{dG}\end{pmatrix}.
\end{gather}
The row is the Hermitian conjugate of the column, as \Eq{eq:equal} requires, because $\mathcal O^+_{HG}$ and each flavor component of $\mathcal O_{uG}$ and $\mathcal O_{dG}$ have the same norm.
In the electroweak sector, the norms are in the ratios $N^+_{HW}:N_{eW}:N_{uW}:N_{dW}=1:2:6:6$, and
\begin{gather}
    16\pi^2
    \begin{pmatrix}\dot C_{eW}\\ \dot C_{uW}\\ \dot C_{dW}\end{pmatrix}
    \supset-g_2
    \begin{pmatrix}Y_e\\ Y_u\\ Y_d\end{pmatrix}
    C^+_{HW}\,,
    \\
    16\pi^2\,\dot C^+_{HW}\supset-g_2
    \begin{pmatrix}2\,Y_e^\dagger & 6\,Y_u^\dagger & 6\,Y_d^\dagger\end{pmatrix}
    \begin{pmatrix}C_{eW}\\ C_{uW}\\ C_{dW}\end{pmatrix},
    \label{eq:HWuW}
\end{gather}
where the row is the Hermitian conjugate of the column, weighted by the same ratios.
The paired entries in Eqs.~\eqref{eq:HGuG}--\eqref{eq:HWuW}, computed from different diagrams, are thus related by ratios of phase-space integrals.

\emph{2-loop/1-loop duality.}
The operator $\mathcal O^+_G$ renormalizes the chromomagnetic dipoles at 1 loop \cite{Alonso:2013hga}:
\begin{equation}
    16\pi^2
    \begin{pmatrix}\dot C_{uG}\\ \dot C_{dG}\end{pmatrix}
    \supset 9\,g_3^2
    \begin{pmatrix}Y_u\\ Y_d\end{pmatrix}
    C^+_G\,,
\end{equation}
and the additional terms of \Eq{eq:main} vanish by field content.
With $N^+_G/N_{uG}=9/2$, \Eq{eq:duality} gives the 2-loop mixing of the dipoles into $\mathcal O^+_G$,
\begin{equation}
    (16\pi^2)^2\,\dot C^+_G\supset 2\,g_3^2
    \begin{pmatrix}Y_u^\dagger & Y_d^\dagger\end{pmatrix}
    \begin{pmatrix}C_{uG}\\ C_{dG}\end{pmatrix},
    \label{eq:CG}
\end{equation}
the Hermitian conjugate of the 1-loop column divided by $N^+_G/N_{uG}$, in agreement with the direct 2-loop computation of Ref.~\cite{EliasMiro:2020tdv}.
For $\mathcal O^+_W$, the 1-loop mixing into the electroweak dipoles vanishes \cite{Alonso:2013hga}, because it requires both fermions of the dipole to be charged under $SU(2)_L$, while every SMEFT dipole contains an $SU(2)_L$ singlet.
Since the additional terms of \Eq{eq:main} vanish here as well, the duality implies that $\mathcal O_{eW}$, $\mathcal O_{uW}$, and $\mathcal O_{dW}$ do not renormalize $\mathcal O^+_W$ at 2 loops, as outlined in the Introduction, although many 2-loop diagrams exist.

\emph{3-loop/1-loop duality.}
The operators $\mathcal O^+_{HW}$, $\mathcal O^+_{HB}$, and $\mathcal O^+_{HWB}$ renormalize $\mathcal O_H$ at 1 loop \cite{Jenkins:2013zja,Alonso:2013hga}:
\begin{equation}
    16\pi^2\,\dot C_H\supset\frac12
    \begin{pmatrix}a_W & a_B & a_{WB}\end{pmatrix}
    \begin{pmatrix}C^+_{HW}\\ C^+_{HB}\\ C^+_{HWB}\end{pmatrix}
    +\text{c.c.}\,,
\end{equation}
with $a_W=3g_2^2(12\lambda-3g_2^2-g_1^2)$, $a_B=3g_1^2(4\lambda-g_2^2-g_1^2)$, and $a_{WB}=3g_1g_2(4\lambda-g_2^2-g_1^2)$.
The additional terms of \Eq{eq:main} vanish here too, by Bose symmetry, field content, and helicity,\footnote{The tree-level form factors of $\mathcal O^+_{HW}$, $\mathcal O^+_{HB}$, and $\mathcal O^+_{HWB}$ on six scalars are orthogonal to that of $\mathcal O_H$, since vectors produce scalar pairs in combinations that are antisymmetric in the four real components of $H$. The $H^4D^2$ operators overlap with $\mathcal O_H$ but are not renormalized by these three operators at 1 loop \cite{Cheung:2015aba}. All other overlaps vanish by field content.} and $N^+_{HW}:N^+_{HB}:N^+_{HWB}:N_H=6:2:3:6$, so \Eq{eq:duality} gives the 3-loop mixing of $\mathcal O_H$ into them:
\begin{equation}
    (16\pi^2)^3
    \begin{pmatrix}\dot C^+_{HW}\\ \dot C^+_{HB}\\ \dot C^+_{HWB}\end{pmatrix}
    \supset\frac{1}{2}
    \begin{pmatrix}a_W\\ 3\,a_B\\ 2\,a_{WB}\end{pmatrix}
    C_H\,.
\end{equation}
These 3-loop mixings are obtained here for the first time, without evaluating any 3-loop integral.
The standard computation, from the UV poles of the off-shell 1-particle-irreducible Green's functions, would instead involve 515 non-scaleless 3-loop diagrams, as counted with QGRAF \cite{Nogueira:1991ex}, besides counterterm diagrams. 

\smallskip
\pdfbookmark[1]{Discussion and outlook}{Discussion and outlook}
\paragraph{\textbf{Discussion and outlook.}}

The relations derived in this Letter connect 1-loop anomalous dimensions to multi-loop ones. This allows us, e.g., to use the 1-loop results of the SMEFT at dimension 6 \cite{Jenkins:2013zja,Jenkins:2013wua,Alonso:2013hga}, 7 \cite{Zhang:2023kvw,Zhang:2023ndw}, and 8 \cite{Chala:2021pll,DasBakshi:2022mwk,Bakshi:2024wzz,Wu:2025qto,DasBakshi:2026ief}, as well as those of general EFTs \cite{Aebischer:2025zxg,Aebischer:2025ddl,Fonseca:2025zjb,Fonseca:2025cls,Misiak:2025xzq}, to obtain the leading mixing of any operator into shorter ones at higher loop orders, without performing any loop integrals. 
The reach grows with the spread of operator lengths at a given dimension, and, for instance, at dimension 8, one can obtain results up to 5 loops.

The Hermiticity of $\tan(\frac{\pi}{2}D)$ in \Eq{eq:selfadj} holds to all orders in the couplings, and we have only extracted its leading consequence. 
Expanding it to higher orders in the couplings yields relations between $\gamma^{(L')}_{ij}$ and $\gamma^{(\ell_i-\ell_j+L')}_{ji}$ for $L'\ge2$, with inhomogeneous terms built from lower-loop data. 
As beyond-leading-order entries are scheme dependent, such relations could constrain which finite renormalizations are mutually consistent, in the same way that Weyl consistency conditions do for marginal couplings \cite{Poole:2019txl}. 
In particular, they may help to fix $\gamma_5$ ambiguities in multi-loop computations in EFTs.

Additionally, the unitarity argument should extend to non-linear order in the Wilson coefficients \cite{Chala:2023jyx,Chala:2023xjy,Liao:2025npz,Bresciani:2023jsu}, to theories with massive particles, and to gravity, where multipole anomalous dimensions are determined by gravitational-wave phase shifts \cite{Ivanov:2025ozg}.

\smallskip
\pdfbookmark[1]{Acknowledgments}{Acknowledgments}
\paragraph{\textbf{Acknowledgments.}}
We thank Gauthier Durieux and Paride Paradisi for insightful discussions. 
L.C.B.\ acknowledges the hospitality of the CERN Theory Department, where this work was initiated.
L.C.B.\ is supported by the Fonds de la Recherche Scientifique -- FNRS through the conventions MIS F.4517.26 ``AMP4EFT'' and IISN 4.4509.26 ``Theory of fundamental interactions.''
ChatGPT and Claude were used to improve the presentation of the results and proofread the manuscript. 

\smallskip
\pdfbookmark[1]{Details of the leading-order relation}{Details of the leading-order relation}
\paragraph{\textbf{Appendix: Details of the leading-order relation.}}

In this Appendix, we detail the coupling counting and the infrared terms that enter the derivation of \Eq{eq:main} from \Eq{eq:selfadj}, and we collect the norms used in the examples.

\emph{Coupling counting.}
A diagram with one insertion of $\Op_k$, $L$ loops, and $n$ external legs has $V_3$ cubic and $V_4$ quartic vertices, of order $g$ and $g^2$, respectively, and $r$ additional gauge fields from the covariant derivatives and field strengths of the operator, of order $g^r$.
The number of external legs is $n=\ell_k+r+V_3+2V_4-2L$, so that the diagram is of order $g^{r+V_3+2V_4}=g^{n-\ell_k+2L}$, which is the order of $F^{(L)}_k(X)$ for $n=n_X$.
Since the counterterm $F^{(0)}_k(X_k)\,\gamma^{(L)}_{kj}$ renormalizes $F^{(L)}_j(X_k)$, the entry $\gamma^{(L)}_{kj}$ is of order $g^{\ell_k-\ell_j+2L}$.
By the length selection rule \cite{Bern:2019wie}, $\Re F_k(X)$ is of order $g^{n_X-\ell_k}$ for $n_X\ge\ell_k$, where only its tree-level part is of this order, and of order $g^{\ell_k-n_X+2}$ otherwise.
Every term on the right-hand side of \Eq{eq:rg} raises the order of the form factor it contains by at least two, and a factor $\gamma_{kj}$ by at least $|\ell_k-\ell_j|+2$, a bound saturated only by the leading entries.
By the triangle inequality, $D\Re F_j(X)$ is then at least of order $g^{|n_X-\ell_j|+2}$. The contribution of a configuration $X$ to $H_{ij}$ is thus at least of order $g^{|n_X-\ell_i|+|n_X-\ell_j|+2}$, and hence at least of order $g^{|\ell_i-\ell_j|+2}$.
For $\ell_i\ge\ell_j$, only the minimal configurations $X_i$ contribute to $H_{ij}$ at leading order, since any other configuration has either $n_X>\ell_i$ or a form factor $\Re F_i(X)$ that starts at loop level, and thus contributes at order $g^{\ell_i-\ell_j+4}$ or higher.
A further power of $D$ either adds a factor of \Eq{eq:rg} or acts on the logarithms of $\Gamma$, turning it into its cusp part $D\Gamma=2\,\partial\Gamma/\partial\log(s/\mu^2)$, which does not depend on the scale.
Three powers of $D$ thus produce at least two factors, so that $\ipf{\Re F_i}{D^3\Re F_j}$ is at least of order $g^{|\ell_i-\ell_j|+4}$, and \Eq{eq:selfadj} reduces to $H_{ij}=H_{ji}^*$ at leading order.

\emph{Infrared terms.}
At 1 loop, the IR operator at Euclidean kinematics is \cite{Catani:1998bh,Sterman:2002qn,Becher:2009cu}
\begin{equation}
    \Gamma^{(1)}(X)=\sum_{a}\gamma^{(1)}_a+\sum_{a<b} T_a\cdot T_b\big[c_\epsilon+c \log(|s_{ab}|/\mu^2)\big]\,,
    \label{eq:IR}
\end{equation}
where $\gamma^{(1)}_a$ are the collinear anomalous dimensions of the particles of $X$, which are Hermitian matrices in flavor space, $T_a$ are the Hermitian gauge generators acting on particle $a$, and $c$ and $c_\epsilon$ are real, the latter containing the poles in the dimensional regulator $\epsilon$.
Thus, at each phase-space point, $\Gamma^{(1)}(X)$ is a Hermitian matrix on the internal labels of $X$, covariant under permutations of identical particles, so that $\ipf{F}{\Gamma^{(1)}F'}=\ipf{\Gamma^{(1)}F}{F'}$ for any $F$ and $F'$, and the IR terms of $H_{ij}$ and $H_{ji}^*$, including their poles, cancel exactly.

\emph{Norms.}
The massless $n$-body phase space has volume
\begin{equation}
    \Phi_n=
    \frac{s^{n-2}}
    {2\,(4\pi)^{2n-3}\,(n-1)!\,(n-2)!}\,.
\end{equation}
The minimal form factors of the operators in Table~\ref{tab:ops} are
\begin{align}
    &F_{G}^+\big(g^-_{A},g^-_{B},g^-_{C}\big)=-3i\sqrt2f^{ABC}\langle12\rangle\langle23\rangle\langle31\rangle\,,
    \\
    &F_{uG}\big(q^-_{i\alpha},\bar u^-_{\beta},H_{j},g^-_{A}\big)=2\sqrt2\epsilon_{ij}T^A_{\alpha\beta}\langle14\rangle\langle24\rangle\,,
    \\
    &F^+_{HG}\big(H_{i},\bar H_{j},g^-_{A},g^-_{B}\big)=-2\delta_{ij}\delta^{AB}\langle34\rangle^2\,,
    \\
    &F_H\big(H_{i_1},H_{i_2},H_{i_3},\bar H_{j_1},\bar H_{j_2},\bar H_{j_3}\big)=6\sum_{\sigma\in S_3}\prod_{n=1}^3\delta_{i_nj_{\sigma(n)}}\,,\label{eq:FFofOH}
\end{align}
where $i,j$ are $SU(2)_L$ and $\alpha,\beta,A,B,C$ color indices, and analogously for $\mathcal O_{dG}$ and the electroweak operators.
Here, $\langle ab\rangle=\det(\lambda_a,\lambda_b)$, where the spinor $\lambda_a$ is defined by $p_{a}^\mu\sigma_\mu=\lambda_a^*\lambda_a^T$, with $\sigma^\mu=(1,\vec\sigma)$.
Since $|\langle ab\rangle|^2=s_{ab}\equiv (p_a+p_b)^2$, the norms require the phase-space averages $\langle f\rangle_n=\Phi_n^{-1}\int\dd\Phi_n\,f$ given by\footnote{For explicit parameterizations of the phase-space measure in terms of spinor-helicity variables, see, e.g., Refs.~\cite{Caron-Huot:2016cwu,Bresciani:2024shu,EliasMiro:2020tdv,Larkoski:2020thc,Degrande:2025uil,Craig:2026oga,Zwiebel:2011bx,Mastrolia:2009dr,Cox:2018wce}.}
\begin{align}
    \langle s_{12}s_{23}s_{31}\rangle_3&=s^3/60\,, \\
    \langle s_{14}s_{24}\rangle_4&=s^2/40\,, \\
    \langle s_{34}^2\rangle_4&=s^2/20\,,
\end{align}
while the form factor of Eq.~\eqref{eq:FFofOH} is constant.
The sum over the internal labels with the symmetry factors of identical particles gives
\begin{align}
    G_{G}^+&=\frac{3\,s^4}{10\,(4\pi)^3}\,,
    &
    G_{uG}&=\frac{s^4}{15\,(4\pi)^5}\,,
    \\
    G_{HG}^+&=\frac{s^4}{15\,(4\pi)^5}\,,
    &
    G_H&=\frac{s^4}{40\,(4\pi)^9}\,,
    \label{eq:norms}
\end{align}
and the other norms of Table~\ref{tab:ops} follow from the respective group-theory factors.

\bibliographystyle{JHEP_notitle}
\bibliography{biblio}

\end{document}